\documentclass[11pt]{article}\usepackage[]{graphicx}\usepackage[]{xcolor}
\makeatletter
\def\maxwidth{ %
  \ifdim\Gin@nat@width>\linewidth
    \linewidth
  \else
    \Gin@nat@width
  \fi
}
\makeatother

\definecolor{fgcolor}{rgb}{0.345, 0.345, 0.345}
\newcommand{\hlnum}[1]{\textcolor[rgb]{0.686,0.059,0.569}{#1}}%
\newcommand{\hlsng}[1]{\textcolor[rgb]{0.192,0.494,0.8}{#1}}%
\newcommand{\hlcom}[1]{\textcolor[rgb]{0.678,0.584,0.686}{\textit{#1}}}%
\newcommand{\hlopt}[1]{\textcolor[rgb]{0,0,0}{#1}}%
\newcommand{\hldef}[1]{\textcolor[rgb]{0.345,0.345,0.345}{#1}}%
\newcommand{\hlkwb}[1]{\textcolor[rgb]{0.69,0.353,0.396}{#1}}%
\newcommand{\hlkwc}[1]{\textcolor[rgb]{0.333,0.667,0.333}{#1}}%
\newcommand{\hlkwd}[1]{\textcolor[rgb]{0.737,0.353,0.396}{\textbf{#1}}}%

\usepackage{framed}
\makeatletter
\newenvironment{kframe}{%
 \def\at@end@of@kframe{}%
 \ifinner\ifhmode%
  \def\at@end@of@kframe{\end{minipage}}%
  \begin{minipage}{\columnwidth}%
 \fi\fi%
 \def\FrameCommand##1{\hskip\@totalleftmargin \hskip-\fboxsep
 \colorbox{shadecolor}{##1}\hskip-\fboxsep
     \hskip-\linewidth \hskip-\@totalleftmargin \hskip\columnwidth}%
 \MakeFramed {\advance\hsize-\width
   \@totalleftmargin\z@ \linewidth\hsize
   \@setminipage}}%
 {\par\unskip\endMakeFramed%
 \at@end@of@kframe}
\makeatother

\definecolor{shadecolor}{rgb}{.97, .97, .97}
\definecolor{messagecolor}{rgb}{0, 0, 0}
\definecolor{warningcolor}{rgb}{1, 0, 1}
\definecolor{errorcolor}{rgb}{1, 0, 0}
\newenvironment{knitrout}{}{} 

\usepackage{alltt}
\usepackage[utf8]{inputenc}
\usepackage[T1]{fontenc}
\usepackage{lmodern}
\usepackage[margin=2.5cm]{geometry}
\usepackage{amsmath, amssymb, amsthm}
\usepackage{booktabs}
\usepackage{comment}
\usepackage{enumitem}
\usepackage{authblk}
\usepackage{float}
\usepackage{placeins} 
\usepackage{xcolor} 
\usepackage[round, authoryear]{natbib}
\usepackage[colorlinks = true, citecolor = blue!60!black, linkcolor = blue!60!black]{hyperref}
\usepackage{orcidlink}
\usepackage{doi}
\makeatletter\g@addto@macro\UrlBreaks{\do\-}\makeatother

\theoremstyle{definition}

\newcommand{\avgPow}{\mathrm{avgPower}}
\newcommand{\avgTIE}{\mathrm{avgT1E}}
\newcommand{\DV}{\mathrm{DV}}
\newcommand{\NV}{\mathrm{NV}}
\newcommand{\DC}{\mathrm{DC}}
\newcommand{\SC}{\mathrm{SC}}

\title{Sample size calculation for Bayesian clinical trials borrowing historical controls}
\author[1]{Saverio~Fontana~\orcidlink{0009-0001-9116-7812}}
\author[1]{Leonhard~Held~\orcidlink{0000-0002-8686-5325}}
\affil[1]{Epidemiology, Biostatistics and Prevention Institute, University of Zurich, Switzerland}
\date{\today}
\IfFileExists{upquote.sty}{\usepackage{upquote}}{}
\begin{document}
\maketitle

\begin{abstract}
Bayesian clinical trials can borrow historical control data through an informative prior in order to randomize fewer patients to the control group. When such a trial is planned, its type I error rate and power depend on the unknown true control mean, and integrating them over a design prior results in an average type I error rate and an average power. A target average power can then be used to calculate the sample size. To our knowledge, this has been done only by simulation, which carries Monte Carlo error and hides how the design choices influence the sample size. Here we obtain closed forms of the average type I error rate and average power for normal and power priors, and from them explicit sample size formulas. We consider a single criterion, a high posterior probability of a benefit, and a dual criterion, which also requires a clinically relevant effect. For normal priors, we show that the effective prior sample size can be directly used to reduce the concurrent control arm. For robust meta-analytic-predictive priors we integrate numerically and provide R functions for the best allocation of a given total of patients and the smallest trial that reaches a target average power. We illustrate the methods in a phase II trial of a treatment for Crohn's disease and additionally study how the planned trials behave when the design prior differs from the analysis prior.

\end{abstract}

\section{Introduction}\label{sec:intro}
Randomized controlled trials (RCTs) remain the gold standard for evaluating the efficacy and safety of novel
therapeutic interventions. However, the clinical development sector is increasingly constrained by rising
operational costs, strict time limitations, and complex ethical considerations \citep{dimasi_innovation_2016}.
For instance, recruiting a sufficient number of patients, particularly for rare diseases, poses a
major obstacle to the development of new treatments, while patients are sometimes randomized to a
placebo arm rather than to an active control arm, which is hard to justify when other effective treatments already exist \citep{freedman_scientific_1987, world_medical_association_world_2025}.
Equal allocation can also lower recruitment rates, as patients may be less inclined to participate if their chance of receiving the new treatment is only 50\% \citep{viele_use_2014}.
One way to address these issues is to borrow data from earlier studies through an informative prior, and the control arm has been found to be the most common target of borrowing in phase II trials \citep{weru2026uptake}.
Regulatory bodies are increasingly supportive of Bayesian methods, as evidenced by recent guidance on their use in clinical trials \citep{fda_bayesian_2026}.

Borrowing is not without risk, because of possible prior-data conflict \citep{viele_use_2014}, the disagreement between the historical and the current data, and it could be necessary to downweight the borrowed information.
The informative prior can do so with a fixed discount, such as the fixed power prior \citep{ibrahim_power_2000}, which borrows the same amount whatever the data show, but it can also borrow dynamically, less under prior-data conflict, as in the empirical Bayes power prior \citep{gravestock2017adaptive}, commensurate priors \citep{hobbs_2011} and the
meta-analytic-predictive (MAP) prior \citep{neuenschwander2010summarizing} and its robust version \citep{schmidli_robust_2014}.
At the extreme, the control arm can be replaced by historical controls altogether, which is attractive in rare and life-threatening diseases,
where randomizing patients to a control is difficult or unethical \citep{mishra2022external}, and regulators have accepted such designs, often conditionally on confirmatory evidence \citep{goring_characteristics_2019}. How many patients the trial needs then depends on how much the historical controls are worth.

Many Bayesian methods exist to calculate the sample size of trials that borrow historical controls, but
there is still a clear need to translate them into practice \citep{marks2026systematic}, and they differ in how they treat the uncertainty about the true control mean.
Some control the length of a posterior interval or a posterior error rate \citep[ch.~13]{chow2008sample}, and a common approach reduces the
control arm by the prior effective sample size (ESS), the number of patients the prior is worth
\citep{viele_use_2014, gsponer_practical_2014, schmidli_robust_2014, walley2015advantages}.
\citet{whitehead2008bayesian} determine the sample size so that, whatever data are observed, the final posterior either shows a benefit or rules out a clinically relevant one.
Other methods rely on the distinction between the analysis prior, which gives the posterior and the decision, and the design prior, the assumed distribution of the true parameter, here the control mean \citep{ohagan_bayesian_2001}. \citet{chen2011bayesian} determine the sample size of non-inferiority trials by simulation, with the design prior on the control mean fixed at a single value, and \citet{yuan2022bayesian} do the same for superiority trials, borrowing with power and robust mixture priors.
\citet{de2007using} instead uses the historical data only in the design prior and not in the analysis, and chooses the sample size so that the expected posterior variance or credible interval length falls below a target.
Integrating the power at a fixed treatment effect over the design prior on the control gives the average power (avgPower). \citet{walley2015advantages} and \citet{calderazzo2026principled} use it to assess the performance of a design, and, to our knowledge, \citet{qi2023sample} are the only ones to use it to determine the sample size,
using Monte Carlo simulation for a MAP prior on the control mean.

Averaging over the design prior accounts for the fact that the type I error rate and the power depend on the true control mean \citep{kopp2024simulating}, and strict control of the type I error rate at every value rules out power gains \citep{kopp-schneider_power_2020}.
\citet{best_beyond_2025} propose to control the average type I error rate (avgT1E) instead of the rate at every value, and show that it is exactly the nominal level for a normal analysis prior when the design prior equals the analysis prior, and approximately equal to it for normal mixture priors.
To our knowledge, however, no closed form of avgPower and avgT1E has been derived, so a sample size calculation based on avgPower required simulation, which carries Monte Carlo error and does not show how the design choices influence it.

In this paper we calculate the sample size of trials that borrow historical controls so that a target avgPower is attained.
We consider normal priors, which include the fixed power prior, and robust MAP priors on the control mean, with a flat prior on the treatment mean.
For normal priors we obtain closed forms for avgPower and avgT1E, under the single criterion,
which requires a high posterior probability of a benefit, and under the dual criterion, which additionally requires a clinically relevant effect \citep{gsponer_practical_2014, fisch2015bayesian, roychoudhury_beyond_2018}.
From the closed forms we derive the sample sizes that attain the target avgPower and we show that, when the design prior equals the analysis prior, each control patient the prior is worth counts as one concurrent control.
For robust MAP priors no closed form is available, so we compute avgPower and avgT1E by
numerical integration and give R functions for the sample size calculation. We also check whether the common reduction of the control arm by the prior ESS reaches the target avgPower.
Finally, we assess how avgPower and avgT1E of the planned trials change with the design prior.

The paper is organized as follows: Section~\ref{sec:setting} introduces the framework and the average metrics,
Section~\ref{sec:closed} computes them in closed form for normal priors, including the fixed power prior, and derives the sample sizes that reach the target avgPower,
and Section~\ref{sec:robust} introduces the robust MAP prior and treats it by numerical integration, with functions for the sample size calculation.
Finally, Section~\ref{sec:applications} illustrates the methods on a phase II trial of a treatment for Crohn's disease, including a sensitivity analysis on the design prior. Section~\ref{sec:discussion}
concludes with a discussion of the results.
Appendix~\ref{app:closed} obtains the closed form of avgPower and the sample size formulas, Appendix~\ref{app:dc} gives additional results under the dual criterion, Appendix~\ref{app:sens} reports further sensitivity results, and Appendix~\ref{app:pkg} gives an example of the sample size calculation in R.

\section{Framework}\label{sec:setting}
\subsection{Notation and decision rules}\label{sec:model}
We consider a two arm randomized trial with a continuous endpoint, in which the control arm receives a placebo or an active treatment, such as the standard of care. Let $\theta_C$ and $\theta_T$ be the true means of the control and treatment arms, and let $\bar y_C$ and $\bar y_T$ be the sample means of the $n_C$ concurrent controls and the $n_T$ treated patients, with total sample size $n = n_C + n_T$. We call the pair $(n_T, n_C)$ the allocation of the patients to the two arms. Outcomes are normal with common standard deviation $\sigma$, so that $\bar y_C \mid \theta_C \sim N(\theta_C, \sigma^2/n_C)$ and $\bar y_T \mid \theta_T \sim N(\theta_T, \sigma^2/n_T)$, independently.
We consider the standard deviation as known from the literature or historical studies, as is common at the design stage \citep{best_beyond_2025}.

We define the treatment effect as $\delta = \theta_T - \theta_C$, so that $\delta > 0$ is considered beneficial. The trial tests $H_0\colon \delta \le \NV$ against $H_1\colon \delta > \NV$ for a null value $\NV$. For ease of notation and without loss of generality, we take $\NV = 0$: subtracting $\NV$ from every treatment outcome replaces $\delta$ by $\delta - \NV$, so for any other null value all results hold with the planned effect $\delta$ replaced by $\delta - \NV$.

The analysis prior $\pi_A$ on the control mean is obtained from historical control data, and the treatment arm has a flat analysis prior, so it borrows nothing. We do not address the selection of suitable historical studies, for which we refer to \citet{ghadessi2020roadmap}.
We consider the trial a success if the posterior probability given the observed means satisfies \[
  P(\delta > 0 \mid \bar y_C, \bar y_T) \ge p,
\]
where $p$ is the success threshold, typically (but not necessarily) $p = 1 - \alpha$, with $\alpha$ the target type I error rate. We call this the single criterion (SC). The dual criterion (DC)
\citep{gsponer_practical_2014, fisch2015bayesian, roychoudhury_beyond_2018} additionally requires a clinical relevance condition,
$P(\delta > \DV \mid \bar y_C, \bar y_T) \ge 0.5$, with a decision value $\DV > 0$, that is,
the posterior median of $\delta$ must exceed $\DV$.

\subsection{Average metrics}\label{sec:metrics}
\label{sec:priors}

Let $P(\text{success} \mid \theta_C, \theta_T)$ be the probability that the trial is a success under the decision rule of Section~\ref{sec:model}, whose posterior probabilities are computed with the analysis prior $\pi_A$ on the control mean, for given true means.
Fixing the treatment effect at $\delta$, so that $\theta_T = \theta_C + \delta$, gives the conditional type I error rate at $\delta = 0$ and the conditional power at $\delta > 0$, both depending on $\theta_C$.

Instead of controlling the type I error rate at every value of the control mean, we average it and the power over a design prior $\pi_D$, the assumed distribution of the true parameter, which is distinct from the analysis prior \citep{ohagan_bayesian_2001, de2007using, chen2011bayesian, yuan2022bayesian} and used only at the planning stage.
Varying the design prior allows us to evaluate a trial under different assumptions about the true parameter value we consider plausible \citep{grieve2016idle} in a
\textit{`what if'} spirit \citep{wang2002simulation}. When $\pi_D = \pi_A$, we say that the two priors are aligned.

We place the design prior on the control mean $\theta_C$, where the historical information is, and define avgPower at $\delta$ and avgT1E \citep{best_beyond_2025} as
\begin{equation} \label{eq:avgpow}
  \avgPow(\delta) = \int P(\text{success} \mid \theta_C, \theta_T = \theta_C + \delta)\, \pi_D(\theta_C)\, d\theta_C,
  \qquad \text{and} \qquad \avgTIE = \avgPow(0).
\end{equation}

Once the sample sizes and the priors are fixed, the control mean is integrated out and avgPower depends only on the true effect $\delta$. If $\pi_D$ is taken to be a Dirac point mass at a value $\theta_C^*$,
both metrics reduce to the conditional type I error rate and power, which vary pointwise with $\theta_C^*$.

We determine the sample size by requiring $\avgPow(\delta) \ge 1 - \beta$, with $1 - \beta$ the target avgPower, at the planned effect $\delta$. For a normal prior this has a closed form (Section~\ref{sec:closed}), and for mixtures such as the robust MAP prior we use numerical integration (Section~\ref{sec:robust}).

\section{Normal Case}\label{sec:closed}

In this section the analysis and design priors on the control arm are normal distributions: we
write the analysis prior as $\pi_A(\theta_C) = N(\mu_A, \sigma^2/n_A)$, where $n_A$
is the ESS of the prior, and the design prior as $\pi_D(\theta_C) = N(\mu_D, \sigma_D^2)$,
so that the priors are aligned when $\mu_D = \mu_A$ and $\sigma_D^2 = \sigma^2/n_A$. Let $m = n_C + n_A$ be the total (augmented) control sample size, i.e., the number of concurrent controls plus the $n_A$ patients the prior is worth.
The posteriors of the two arm means are then
$\theta_C \mid \bar y_C \sim N\!\left(\lambda\bar y_C + (1-\lambda)\mu_A,\, \sigma^2/m\right)$ with $\lambda = n_C/m$ the weight of the concurrent controls,
 and $\theta_T \mid \bar y_T \sim N(\bar y_T,\, \sigma^2/n_T)$. Then the treatment effect $\delta = \theta_T - \theta_C$ has the posterior
\begin{alignat*}{2}
  \delta \mid \bar y_C, \bar y_T &\sim N\!\left(\hat\delta,\, \sigma_{\mathrm{post}}^2\right), \qquad & \text{where}\quad & \hat\delta = \bar y_T - \lambda\bar y_C - (1-\lambda)\mu_A, \\
  & & \text{and}\quad & \sigma_{\mathrm{post}}^2 = \sigma^2\left(\frac{1}{n_T} + \frac{1}{m}\right).
\end{alignat*}
Thus, the SC and the DC hold if
\[
  \text{SC:}\quad \hat\delta \ge k = z_p\sigma_{\mathrm{post}},
  \qquad \text{and} \qquad
  \text{DC:}\quad \hat\delta \ge \max\{k,\, \DV\}.
\]
All the derivations of this section are in Appendix~\ref{app:closed_1}, including the case of using a success threshold other than 0.5 for the second condition of the DC.

\subsection{Average metrics in closed form}\label{sec:normal-oc}

Let the control mean follow the design prior, $\theta_C \sim N(\mu_D, \sigma_D^2)$, with $\theta_T = \theta_C + \delta$. For a fixed $\theta_C$, $\hat\delta$ is normal with mean $(1-\lambda)(\theta_C - \mu_A) + \delta$ and variance $\sigma_{\mathrm{cond}}^2 = \lambda^2\sigma^2/n_C + \sigma^2/n_T$.
Averaging over the design prior gives the marginal distribution of $\hat\delta$, normal with mean
$(1-\lambda)(\mu_D - \mu_A) + \delta$ and variance
$\sigma_{\mathrm{marg}}^2 = \sigma_{\mathrm{cond}}^2 + (1-\lambda)^2\sigma_D^2$. Since the average power is the probability of success under this marginal distribution, we can write it as
\begin{equation}\label{eq:closed}
  \avgPow(\delta) = 1 - \Phi\!\left(\frac{k - \{(1-\lambda)(\mu_D - \mu_A) + \delta\}}{\sigma_{\mathrm{marg}}}\right),
\end{equation}
and avgT1E is obtained for $\delta = 0$. With a mixture design prior $\sum_j w_j N(\mu_j, \sigma_j^2)$ and a normal analysis prior, avgPower is the weighted sum $\sum_j w_j \avgPow_j(\delta)$, where $\avgPow_j(\delta)$ is Equation~\eqref{eq:closed} with $\mu_D = \mu_j$ and $\sigma_D^2 = \sigma_j^2$.

The term $(1-\lambda)(\mu_D - \mu_A)$ in Equation~\eqref{eq:closed} is the bias that the analysis prior introduces under drift, the difference between the true control mean and the historical one \citep{viele_use_2014}. Here the drift is the distance $\mu_D - \mu_A$ between the center of the design prior and the prior mean, and it shifts the argument of $\Phi(.)$. Since $\sigma_{\mathrm{marg}}^2 > \sigma_{\mathrm{cond}}^2$, the average metrics are closer to 0.5 than the conditional ones at $\theta_C = \mu_D$. When the design prior becomes completely vague ($\sigma_D^2 \to \infty$), $\sigma_{\mathrm{marg}}^2$ diverges for any analysis prior with $n_A > 0$, so both avgPower and avgT1E converge to $\Phi(0) = 0.5$, consistently with \citet{best_beyond_2025}, who find avgT1E values close to 0.5 under a very vague design prior.

When the priors are aligned, we have $\sigma_{\mathrm{marg}}^2 = \sigma_{\mathrm{post}}^2$ and, for the
SC,
\begin{equation}\label{eq:aligned_avg}
  \avgPow(\delta) = \Phi\!\left(\frac{\delta}{\sigma_{\mathrm{post}}} - z_p\right), \qquad \text{and} \qquad \avgTIE = 1 - p.
\end{equation}
In this case, avgPower is that of a two sample $z$-test with $n_T$ treated patients and $m = n_C + n_A$ controls, and avgT1E is exactly the nominal level \citep{best_beyond_2025}. Equation~\eqref{eq:closed} falls back to the two sample $z$-test also in the case of a flat analysis prior, whatever the design prior, since there is no borrowing ($n_A = 0$). Under the DC avgT1E is never larger than under the SC, because of the additional second requirement.

\subsection{Sample size calculation}\label{sec:samplesize}
The sample size is computed under aligned priors.
This is the coherent choice at the planning stage, since from a strictly Bayesian
viewpoint the analysis prior is the best reflection of the evidence and should
be used throughout \citep{best_beyond_2025}. A design prior that differs from the analysis prior serves as a sensitivity analysis, not as a design assumption. From Equation~\eqref{eq:aligned_avg}, we obtain that $\avgPow(\delta) \ge 1 - \beta$ at a specific $\delta$ is satisfied if and only if \begin{equation}\label{eq:constraint}
  \frac{1}{n_T} + \frac{1}{m} \le \frac{2}{n_0^{\SC}}, \qquad \text{where} \qquad
  n_0^{\SC} = \frac{2\sigma^2(z_p + z_{1-\beta})^2}{\delta^2}.
\end{equation}
Here $n_0^{\SC}$ is the standard sample size per group of a balanced two arm trial without borrowing, with a one sided $z$-test of level $1 - p$ and power $1 - \beta$ \citep[ch.~3]{chow2008sample}, so the inequality says that the harmonic mean of $n_T$ and $m$ must be at least $n_0^{\SC}$.
For the DC the same inequality holds with $n_0^{\SC}$ replaced by $n_0^{\DC}$, a constant defined together with its derivation in Appendix~\ref{app:dc_normal}.

Under aligned priors, each of the $n_A$ patients the analysis prior is worth counts exactly as a concurrent
control for avgPower, since $n_C$ and $n_A$ enter Inequality~\eqref{eq:constraint} only through $m$. This equivalence was known for the posterior of
$\delta$, whose variance is that of $m$ observations, but not for avgPower, which is a property of the trial over repetitions.

Because of this equivalence, Inequality~\eqref{eq:constraint} is the classical sample size equation of a two sample
$z$-test with $m$ in place of $n_C$ and $n_A$ of the $m$ control patients coming from the prior.
For a given control arm, the treatment arm needs $n_T \ge n_0^{\SC}m/(2m - n_0^{\SC})$ patients, and for a given treatment arm the control arm needs $m \ge n_0^{\SC}n_T/(2n_T - n_0^{\SC})$. In each case the arm that is fixed must have more than $n_0^{\SC}/2$ patients, counting the $n_A$ patients the prior is worth for the control arm ($m > n_0^{\SC}/2$), otherwise no size of the other arm reaches the target. For a given total $n = n_C + n_T$, avgPower is highest for the balanced allocation $n_T = m$, so for $n_A \le n_0^{\SC}$ the smallest trial reaching a target avgPower has $n_T = m = n_0^{\SC}$, that is,
\begin{equation}\label{eq:smallest}
  n_T = n_0^{\SC}, \qquad n_C = n_0^{\SC} - n_A, \qquad n^* = 2n_0^{\SC} - n_A,
\end{equation}
and each of the $n_A$ patients the prior is worth replaces one concurrent control.

When the prior is highly informative, $n_A > n_0^{\SC}$, it already provides more control information than the target avgPower requires: the value $n_C = n_0^{\SC} - n_A$ would be negative, so the control arm is dropped and all patients are allocated to the treatment arm, with $n_C = 0$, $m = n_A$ and $n_T = n$. The trial is then a single arm trial against the historical control, an extreme form of borrowing \citep{viele_use_2014}, where prior-data conflict cannot be checked. \citet{whitehead2008bayesian} also set the control arm to zero when the prior is strongly informative, and regard this as a natural consequence of the Bayesian approach, in which prior opinion stands in for data. With $n_C = 0$, the inequality $1/n + 1/n_A \le 2/n_0^{\SC}$ becomes
\begin{equation}\label{eq:smallest_sat}
  n^* = n_T = \frac{n_0^{\SC}n_A}{2n_A - n_0^{\SC}},
\end{equation}
which decreases towards $n_0^{\SC}/2$ as $n_A \to \infty$, since even with unlimited control information the treatment arm still requires $n_0^{\SC}/2$ patients.

\citet{whitehead2008bayesian} reach the same Inequality~\eqref{eq:constraint} from a different criterion: they require
the final posterior to be conclusive whatever the observed
means $\bar y_C$ and $\bar y_T$ are, that is, the trial ends either in success,
\[
  P(\delta > 0 \mid \bar y_C, \bar y_T) \ge \eta,
\]
or in failure,
\[
  P(\delta < \delta^* \mid \bar y_C, \bar y_T) \ge \zeta,
\]
where $\delta^*$ is the target effect and $\eta$ and $\zeta$ are thresholds, so that no observed data can yield an inconclusive result. Setting $\eta = p$, $\zeta = 1 - \beta$ and $\delta^* = \delta$ reduces to Inequality~\eqref{eq:constraint}. The two criteria answer different questions, one about how often the trial
succeeds and one about whether it can end without a conclusion, yet under aligned normal priors they result in the same sample sizes: a trial sized for one criterion also meets the other.

\subsection{Fixed power prior}\label{sec:powerprior}
The power prior \citep{ibrahim_power_2000} raises the likelihood of $n_H$ historical control patients to a power $a_0 \in [0,1]$ fixed in advance,
\[
\pi(\theta_C \mid \bar y_H, a_0) \propto \mathcal{L}(\theta_C \mid \bar y_H)^{a_0} \, \pi_0(\theta_C),
\]
where $\bar y_H$ is the mean of the historical controls and $\pi_0$ the initial prior, so that $a_0 = 0$ ignores them and $a_0 = 1$ pools them fully.
With a flat initial prior the power prior is a normal prior with $\mu_A = \bar y_H$ and
ESS $n_A = a_0 n_H$, so all results of Sections~\ref{sec:normal-oc} and~\ref{sec:samplesize} hold with these values.
If $a_0$ depends on the data, as in the empirical Bayes power prior \citep{gravestock2017adaptive}, no closed form is available.
\section{Robust Meta-Analytic-Predictive Priors}\label{sec:robust}
\subsection{The MAP and robust MAP priors}\label{sec:motivation}

The meta-analytic-predictive (MAP) prior is the posterior predictive distribution of the control mean of the new trial, given the historical studies, in a hierarchical model that assumes the studies and the new trial are exchangeable \citep{neuenschwander2010summarizing}. The between study standard deviation $\tau$ governs the borrowing: a small $\tau$ leads to more borrowing, as if all studies shared one control mean, and a large $\tau$ leads to less.

The MAP prior is evaluated by MCMC and approximated by a mixture of $J$ normal components, $\sum_{j=1}^{J} w_j N(\mu_j, \sigma_j^2)$, fitted by the EM algorithm \citep{weber_applying_2021}. The mixture is conjugate to the normal likelihood, so the posterior is again a normal mixture. In what follows, we refer to this mixture approximation as the MAP prior.

The MAP prior may react slowly when the historical and current data disagree, and can therefore be augmented with a weakly informative component, which gives the robust MAP prior \citep{schmidli_robust_2014},
\[
  \pi_{\mathrm{Robust}}(\theta_C) = (1 - \omega)\, \pi_{\mathrm{MAP}}(\theta_C) + \omega\, N(\theta_C; \mu_R, \sigma_R^2),
\]
where $\omega \in [0, 1]$ is the prior weight that the new trial is not exchangeable with the historical controls, and $\mu_R$ and $\sigma_R^2$ are the location and variance of the robust component. The borrowing is dynamic because the weights are updated by the data: under prior-data conflict the robust component explains the data better, so its posterior weight exceeds $\omega$ and the historical component is downweighted. Following \citet{schmidli_robust_2014}, we set the robust component to a unit information prior \citep{kass1995reference}, a normal with variance $\sigma_R^2 = \sigma^2$ and $\mu_R$ equal to the mean of the MAP prior.

The specification of $\omega$, $\mu_R$ and $\sigma_R^2$ is not trivial. A wider robust component reduces the bias under large drift, but a very dispersed one explains the data poorly even under conflict and therefore receives a low posterior weight (Lindley's paradox) \citep{ratta2026interplay}.

\subsection{Average metrics by numerical integration}\label{sec:robust-oc}
For a mixture analysis prior there is no closed form for the average metrics, because the posterior
weights depend on the data.
Therefore, we compute the conditional power and type I error rate using the R package \texttt{RBesT} \citep{weber_applying_2021} and integrate the result numerically over the design prior of $\theta_C$ to
obtain the average metrics of Equation~\eqref{eq:avgpow}. The calculation is deterministic, so it
has no Monte Carlo error. We checked it against the closed form of Equation~\eqref{eq:closed} for normal priors, and the two agree to within $10^{-5}$.

\subsection{Sample size calculation}\label{sec:robust-size}
In the robust MAP case, aligned priors are not the right choice for sample size determination: the robust component is a device
to discount the historical controls when they conflict with the new data, and not a belief about the control mean. We therefore use the MAP prior as design prior, whichever analysis prior is used. As in the normal case, we look for the smallest total sample size $n = n_T + n_C$ with
$\avgPow(\delta) \ge 1 - \beta$ at the planned effect $\delta$.

The sample size calculation is implemented in the R package \texttt{avgPowerSSD}, which is built on \texttt{RBesT}. It relies on two properties of avgPower that hold in the normal case by Inequality~\eqref{eq:constraint}, and that we checked numerically for the robust MAP priors: it increases with each arm when the other is fixed, and it has a single maximum in $n_T$ for a fixed total $n$. The function \texttt{ssize\_total2S()} returns the smallest total $n$ whose best allocation reaches the target. The function \texttt{ssize\_alloc2S()} returns the allocation with the highest avgPower for a given total $n$. The function \texttt{ssize\_arm2S()} returns the smallest size of one arm that reaches the target for a given size of the other arm. The sample sizes are decimal, and are rounded up in practice.

\subsection{Sample size from the prior ESS}\label{sec:ess}
A common approach is to reduce the control arm by the prior effective sample size (ESS), which puts the information of a prior on the scale of the trial, as a number of virtual patients \citep{neuenschwander2020predictively}. For a normal prior the ESS is exact, while for a mixture such as the robust MAP prior there is no consensus on how to define the ESS, which is not unique and not the weighted average of the ESS of its components. The expected local information ratio (ELIR) is predictively consistent \citep{neuenschwander2020predictively}, the moment method is conservative and the method of \citet{morita2008determining} is liberal \citep{weber_applying_2021}. All of them depend on the prior alone and not on the data of the new trial, whereas the effective current sample size (ECSS) \citep{wiesenfarth2020quantification} also depends on the true control mean and on the sample size that we want to calculate, so it cannot be used directly for this purpose.

We therefore use the ESS from the moment, ELIR and Morita methods as $n_A$ to obtain the smallest trial that satisfies Inequality~\eqref{eq:constraint}, and compute avgPower of that trial by numerical integration, to see how far it is from the target.

\section{Application}\label{sec:applications}

We apply the methods to a proof of concept trial of secukinumab against placebo in Crohn's disease \citep{hueber2012secukinumab}.
The primary endpoint is the change from baseline to week 6 in the Crohn's Disease Activity Index (CDAI), where lower scores mean clinical
improvement. To follow the convention of considering higher values of the endpoint beneficial, we analyze the reduction in CDAI, that is, minus the change from baseline, so that $\delta = \theta_T - \theta_C$ is positive when the treatment works.
The standard deviation of the endpoint, estimated from previous studies, is $\sigma = 88$ and the MAP prior is obtained from 671
patients in the placebo arms of six earlier Crohn's disease trials.
The hyperpriors are a unit information prior $N(0, \sigma^2)$ on the population mean and a half normal prior with scale $\sigma/2 = 44$ on the between study
standard deviation $\tau$ \citep{best_beyond_2025}, a common family for the heterogeneity \citep{rover2021weakly}.
The trial is a success under the SC when $P(\delta > 0 \mid \bar y_C, \bar y_T) \ge 0.95$, and under the DC when in addition $P(\delta > 50 \mid \bar y_C, \bar y_T) \ge 0.5$.
We plan the trial for a target avgPower of 80\% at the effect $\delta = 60$.

\subsection{Normal priors}\label{sec:crohn-normal}

The closed form needs a normal prior, so the MAP prior obtained from the historical studies is approximated by the normal with about its mean and variance, 49.8 and $19.3^2$, which we round to $N(50, \sigma^2/20)$.
This prior, with ESS $n_A = 20$ control patients, is used as both analysis and design prior.

Table~\ref{tab:normal} gives, under each criterion, the constant $n_0$ in Inequality~\eqref{eq:constraint} and the smallest trial reaching
the target avgPower. Without borrowing, the smallest trial has $53.2$ patients under the SC and
$219.4$ under the DC, so, as expected, borrowing saves exactly $n_A = 20$ controls under both criteria.

\begin{table}[H]

\caption{\label{tab:normal}Smallest trial that reaches an avgPower of 80\% at $\delta = 60$ with the normal prior as analysis and design prior, with total sample size $n^*$.}
\centering
\begin{tabular}[t]{lrrrr}
\toprule
Criterion & $n_0$ & $n_T$ & $n_C$ & $n^*$\\
\midrule
SC & 26.6 & 26.6 & 6.6 & 33.2\\
DC & 109.7 & 109.7 & 89.7 & 199.4\\
\bottomrule
\end{tabular}
\end{table}

Figure~\ref{fig:nstar} shows the smallest trial against the prior ESS $n_A$ for each criterion. Up to $n_A = n_0^{\SC}$ ($n_0^{\DC}$ for the DC), marked by the vertical dotted line, the smallest trial decreases linearly, since each additional patient the prior is worth replaces exactly one concurrent control.
Beyond this point, the control arm is empty and the smallest trial flattens towards the number of treated patients required with unlimited control information, $n_0^{\SC}/2$ ($n_0^{\DC}/2$ for the DC), marked by the horizontal dashed line.

\begin{knitrout}
\definecolor{shadecolor}{rgb}{0.969, 0.969, 0.969}\color{fgcolor}\begin{figure}[ht]

{\centering \includegraphics[width=\textwidth]{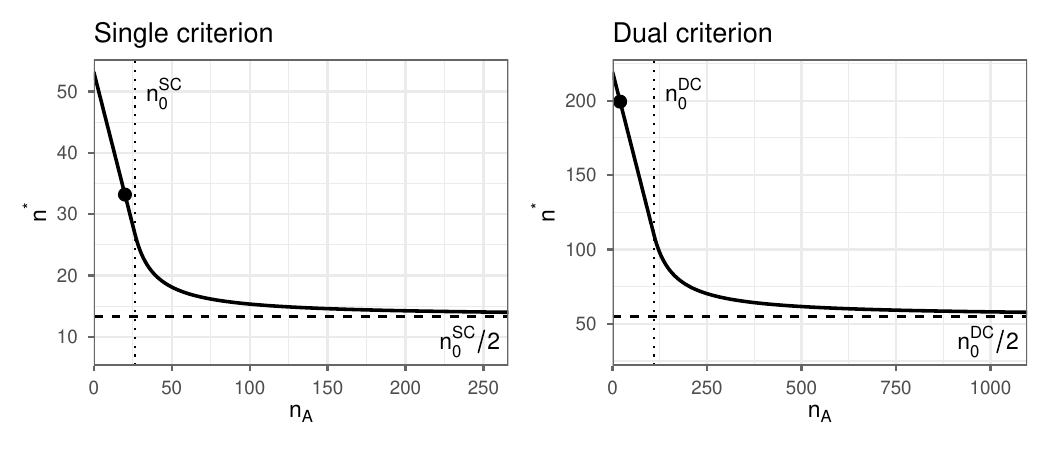} 

}

\caption[Smallest trial $n^*$ that reaches an avgPower of 80\% at $\delta = 60$, against the prior ESS $n_A$, with a normal prior as analysis and design prior, under the SC (left) and the DC (right)]{Smallest trial $n^*$ that reaches an avgPower of 80\% at $\delta = 60$, against the prior ESS $n_A$, with a normal prior as analysis and design prior, under the SC (left) and the DC (right). The vertical dotted line is $n_0^{\SC}$ ($n_0^{\DC}$), beyond which the control arm is empty, the horizontal dashed line is $n_0^{\SC}/2$ ($n_0^{\DC}/2$), the number of treated patients needed with unlimited control information, and the dot is the smallest trial for $n_A = 20$.}\label{fig:nstar}
\end{figure}

\end{knitrout}

\subsection{Robust MAP priors}\label{sec:crohn-robust}
The MAP prior based on the historical studies is the mixture $0.51\,N(51.7, 18.3^2) + 0.39\,N(47.0, 7.3^2) + 0.10\,N(50.8, 42.2^2)$,
which we use as design prior throughout.
The analysis prior is this mixture or its robust version, which adds a unit information component $N(50, 88^2)$, centered at the rounded mean of the MAP prior, with weight $\omega \in \{0.2, 0.35, 0.5\}$ (Figure~\ref{fig:priors}).
All results in this subsection are for the SC, and the same results under the DC are in Appendix~\ref{app:dc_MAP}.

Table~\ref{tab:sizes} gives the smallest trial that reaches an avgPower of 80\% at $\delta = 60$, from \texttt{ssize\_total2S()}.
Planning with the MAP prior as both analysis and design prior assumes no drift, and it leads to a single arm trial against the
historical control, as for a strongly informative normal prior. Its avgT1E is $0.05$, the nominal level, as \citet{best_beyond_2025} empirically show for aligned priors.
The robust priors, instead, require a non-empty control arm and a larger trial as $\omega$ grows, and their avgT1E is below $0.05$.

\begin{knitrout}
\definecolor{shadecolor}{rgb}{0.969, 0.969, 0.969}\color{fgcolor}\begin{figure}[ht]

{\centering \includegraphics[width=\maxwidth]{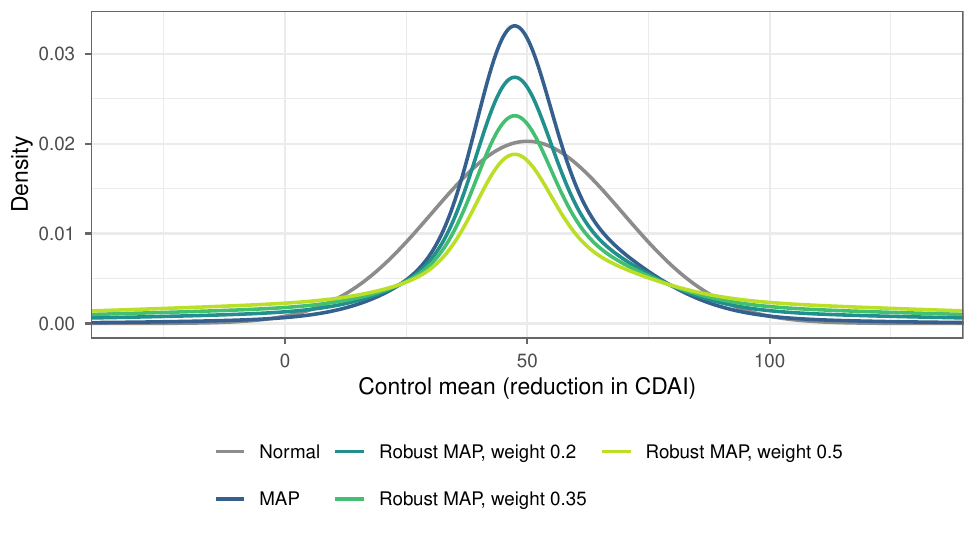} 

}

\caption{Analysis priors on the reduction in CDAI: the normal approximation of the MAP prior used in Section~\ref{sec:crohn-normal}, the MAP prior, a mixture of three normal distributions, and the robust MAP priors with weights 0.2, 0.35 and 0.5. All priors have a mean of about 50, but their modes differ: 47.4 for the MAP and robust MAP priors and 50 for the normal approximation.}\label{fig:priors}
\end{figure}

\end{knitrout}

Table~\ref{tab:splits} compares the best allocations at fixed totals $n_T + n_C = n \in \{20, 40, 60\}$, from \texttt{ssize\_alloc2S()}, while
Table~\ref{tab:constrained} shows the smallest trial, from \texttt{ssize\_arm2S()}, when only a fixed number of
controls $n_C \in \{0, 5, 10, 15, 20\}$ is available, written as treated plus controls.
At a fixed total, avgPower decreases with $\omega$ but stays above that without borrowing, with a gain that shrinks as the total grows, and the best allocation puts more patients on treatment the more the prior is worth.
As before, only the MAP prior can run without controls, whereas the robust priors require a minimum number, which increases with $\omega$.

\begin{table}

\caption{\label{tab:sizes}Smallest trial that reaches an avgPower of 80\% at $\delta = 60$ under the SC, with total sample size $n^*$.}
\centering
\begin{tabular}[t]{lrrrr}
\toprule
Analysis prior & $n_T$ & $n_C$ & $n^*$ & avgT1E\\
\midrule
MAP ($\omega = 0$) & 29.5 & 0.0 & 29.5 & 0.050\\
Robust MAP ($\omega = 0.2$) & 24.7 & 12.9 & 37.6 & 0.044\\
Robust MAP ($\omega = 0.35$) & 24.8 & 15.5 & 40.3 & 0.043\\
Robust MAP ($\omega = 0.5$) & 25.0 & 17.7 & 42.7 & 0.043\\
No borrowing & 26.6 & 26.6 & 53.2 & 0.050\\
\bottomrule
\end{tabular}
\end{table}

\begin{table}
\centering
\caption{\label{tab:splits}Best allocation of a fixed total of 20, 40 and 60 patients, written as $n_T + n_C$, with its avgPower under the SC.}
\centering
\resizebox{\ifdim\width>\linewidth\linewidth\else\width\fi}{!}{
\begin{tabular}[t]{lrrrrrr}
\toprule
\multicolumn{1}{c}{ } & \multicolumn{2}{c}{$n = 20$} & \multicolumn{2}{c}{$n = 40$} & \multicolumn{2}{c}{$n = 60$} \\
\cmidrule(l{3pt}r{3pt}){2-3} \cmidrule(l{3pt}r{3pt}){4-5} \cmidrule(l{3pt}r{3pt}){6-7}
Analysis prior & Allocation & avgPower & Allocation & avgPower & Allocation & avgPower\\
\midrule
MAP ($\omega = 0$) & 20.0 +  0.0 & 0.723 & 30.7 +  9.3 & 0.857 & 40.3 + 19.7 & 0.929\\
Robust MAP ($\omega = 0.2$) & 14.1 +  5.9 & 0.607 & 26.0 + 14.0 & 0.817 & 36.6 + 23.4 & 0.913\\
Robust MAP ($\omega = 0.35$) & 13.1 +  6.9 & 0.572 & 24.6 + 15.4 & 0.798 & 35.2 + 24.8 & 0.904\\
Robust MAP ($\omega = 0.5$) & 12.3 +  7.7 & 0.545 & 23.6 + 16.4 & 0.779 & 34.1 + 25.9 & 0.894\\
No borrowing & 10.0 + 10.0 & 0.452 & 20.0 + 20.0 & 0.695 & 30.0 + 30.0 & 0.840\\
\bottomrule
\end{tabular}}
\end{table}

\begin{table}

\caption{\label{tab:constrained}Smallest trial reaching an avgPower of 80\% when only $n_C$ concurrent controls are available, written as $n_T + n_C$, under the SC. A ``-'' means that avgPower stays below 80\% for every number of treated patients up to 1000.}
\centering
\begin{tabular}[t]{lrrrrr}
\toprule
Analysis prior & $n_C = 0$ & $n_C = 5$ & $n_C = 10$ & $n_C = 15$ & $n_C = 20$\\
\midrule
MAP ($\omega = 0$) & 29.5 + 0 & 25.4 + 5 & 22.0 + 10 & 20.1 + 15 & 18.9 + 20\\
Robust MAP ($\omega = 0.2$) & - & 65.3 + 5 & 28.8 + 10 & 22.9 + 15 & 20.4 + 20\\
Robust MAP ($\omega = 0.35$) & - & - & 36.5 + 10 & 25.3 + 15 & 21.6 + 20\\
Robust MAP ($\omega = 0.5$) & - & - & 51.6 + 10 & 28.6 + 15 & 23.1 + 20\\
No borrowing & - & - & - & 117.3 + 15 & 39.7 + 20\\
\bottomrule
\end{tabular}
\end{table}

Table~\ref{tab:ess} reports the ESS from the moment, ELIR and Morita methods and avgPower of the resulting trial under the MAP design prior, for a target of 80\%. Using the prior ESS as $n_A$ in Inequality~\eqref{eq:constraint} either gives a larger trial than needed or misses the target: the moment method gives an avgPower above the target, requiring more patients than necessary, while the ELIR and Morita methods give an avgPower below it.

\begin{table}

\caption{\label{tab:ess}Prior ESS from the moment, ELIR and Morita methods, and avgPower of the smallest trial that satisfies Inequality~\eqref{eq:constraint} with the prior ESS as $n_A$, for a target of 80\%, under the SC.}
\centering
\begin{tabular}[t]{lrrrrrr}
\toprule
\multicolumn{1}{c}{ } & \multicolumn{2}{c}{Moment} & \multicolumn{2}{c}{ELIR} & \multicolumn{2}{c}{Morita} \\
\cmidrule(l{3pt}r{3pt}){2-3} \cmidrule(l{3pt}r{3pt}){4-5} \cmidrule(l{3pt}r{3pt}){6-7}
Analysis prior & ESS & avgPower & ESS & avgPower & ESS & avgPower\\
\midrule
MAP ($\omega = 0$) & 20.8 & 0.81 & 40.8 & 0.72 & 101.5 & 0.66\\
Robust MAP ($\omega = 0.2$) & 4.2 & 0.86 & 29.6 & 0.33 & 98.2 & 0.31\\
Robust MAP ($\omega = 0.35$) & 2.6 & 0.86 & 22.1 & 0.63 & 94.6 & 0.09\\
Robust MAP ($\omega = 0.5$) & 1.9 & 0.85 & 15.4 & 0.74 & 89.4 & 0.03\\
\bottomrule
\end{tabular}
\end{table}

\subsection{Sensitivity analysis}\label{sec:crohn-drift}
Sample sizes are determined using the MAP prior as design prior, that is, assuming that the control mean of the new trial follows the historical data.
To see how they behave when it does not, we change this assumption in a sensitivity analysis, as recommended for historical controls \citep{ghadessi2020roadmap}.
Writing the MAP prior as $\pi_D(\theta_C) = \sum_{j} w_j\, N(\mu_j, \sigma_j^2)$, we consider the following alternatives for the design prior:
\begin{itemize}
  \item Shifted: $\sum_{j} w_j\, N(\mu_j + s, \sigma_j^2)$, with $s > 0$ when the control does better than the historical controls suggest.
  \item Scaled: $\sum_{j} w_j\, N(\mu_j, c^2\sigma_j^2)$, with a scale factor $c$ and the means unchanged.
  \item Replaced entirely: a skeptical prior $N(90, 17.6^2)$ from the best historical control study, as in \citet{best_beyond_2025}, so the control does much better than the MAP prior assumes,
        an optimistic prior $N(36, 4.9^2)$ from the worst historical control study, so the control does worse, and a Dirac point mass at the historical control mean of 50, which gives the conditional metrics.
\end{itemize}
We consider trials with a fixed total of 40 patients, allocated as in Table~\ref{tab:splits}, so that all analysis priors are compared at the same total, and the same analysis for the smallest trials of Table~\ref{tab:sizes} is reported in Appendix~\ref{app:sens}.

Shifting the design prior (Figure~\ref{fig:shifted}) identifies the sweet spot \citep{viele_use_2014}, the range of shifts
in which a trial has both a lower avgT1E and a higher avgPower than the trial without borrowing.
In the figure, the dark gray area is the sweet spot of the MAP prior, from about $-18$ to $0$ CDAI points, which is common to all the trials with borrowing,
while the light gray area is that of the robust prior with $\omega = 0.5$, from about $-19$ to $5$, so the sweet spot widens with $\omega$
almost entirely on the positive side, where the control does better than the historical controls suggest.
Outside its sweet spot, a trial has an avgT1E above its nominal level for positive shifts
and an avgPower lower than the trial without borrowing for negative shifts.

Scaling the design prior by a factor $c > 1$ (Figure~\ref{fig:scaled}) makes the MAP prior
lose avgPower and raises its avgT1E, whereas the robust priors are much less affected. As the design prior becomes vaguer, both metrics of the trials with borrowing move towards 0.5, as shown analytically for a normal design prior in Section~\ref{sec:normal-oc}.

Replacing the design prior entirely (Figure~\ref{fig:switched}) shows that the skeptical prior inflates avgT1E and the optimistic prior reduces avgPower, most for the MAP prior.
The Dirac prior fixes the control mean at its historical value and gives the conditional type I error rate and power, which are respectively lower and higher than avgT1E and avgPower under the MAP design prior,
because averaging over the uncertainty on the control mean pulls both towards 0.5.

In all three analyses, a larger weight $\omega$ makes the metrics less sensitive to a wrong design prior, at the price of the borrowing gain.

\begin{knitrout}
\definecolor{shadecolor}{rgb}{0.969, 0.969, 0.969}\color{fgcolor}\begin{figure}[ht]

{\centering \includegraphics[width=\maxwidth]{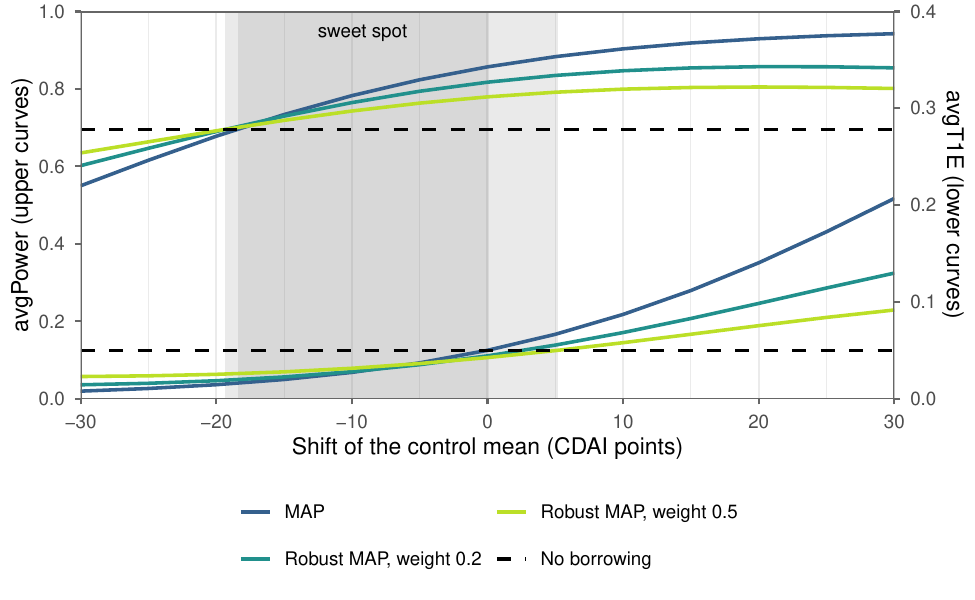} 

}

\caption{Trials with a total of 40 patients, allocated as in Table~\ref{tab:splits}, under the SC: avgPower (upper curves, left axis) and avgT1E (lower curves, right axis) when the MAP design prior is shifted by $s$ CDAI points. The lines are the analysis priors, the dashed line is the trial without borrowing, and the dark and light gray areas are the sweet spots (the shifts at which a trial has both a lower avgT1E and a higher avgPower than the trial without borrowing) of the MAP prior and of the robust MAP prior with $\omega = 0.5$. The sweet spot of the robust MAP prior with $\omega = 0.2$ contains the dark area and lies within the light one. The robust MAP prior with $\omega = 0.35$ is not shown, since its curves lie between those with $\omega = 0.2$ and $\omega = 0.5$.}\label{fig:shifted}
\end{figure}

\end{knitrout}

\begin{knitrout}
\definecolor{shadecolor}{rgb}{0.969, 0.969, 0.969}\color{fgcolor}\begin{figure}[ht]

{\centering \includegraphics[width=\maxwidth]{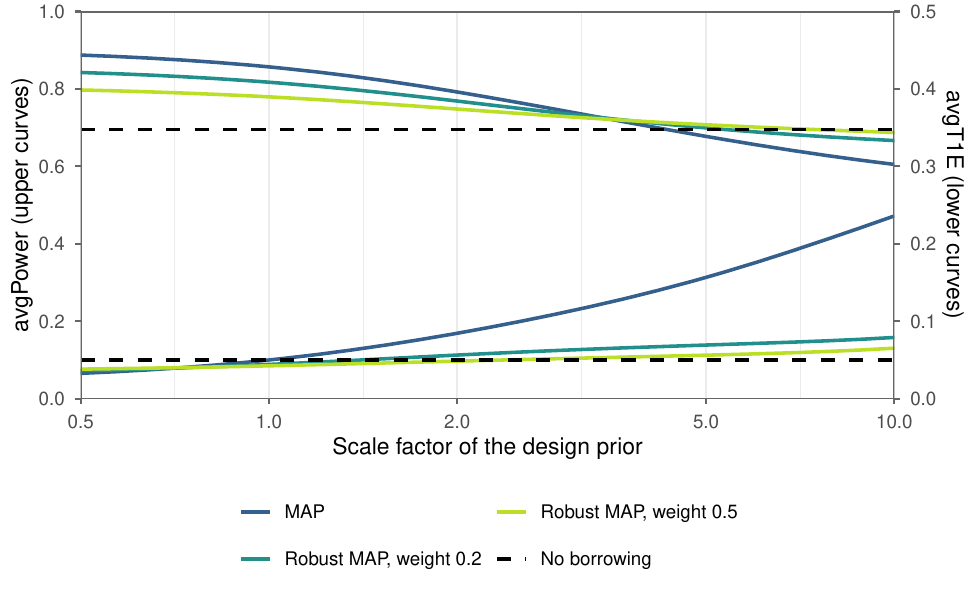} 

}

\caption{Trials with a total of 40 patients, allocated as in Table~\ref{tab:splits}, under the SC: avgPower (upper curves, left axis) and avgT1E (lower curves, right axis) when the standard deviations of the MAP design prior are multiplied by a factor $c$ and its means are unchanged. The lines are the analysis priors, and the dashed line is the trial without borrowing. The robust MAP prior with $\omega = 0.35$ is not shown, since its curves lie between those with $\omega = 0.2$ and $\omega = 0.5$.}\label{fig:scaled}
\end{figure}

\end{knitrout}

\begin{knitrout}
\definecolor{shadecolor}{rgb}{0.969, 0.969, 0.969}\color{fgcolor}\begin{figure}[ht]

{\centering \includegraphics[width=\textwidth]{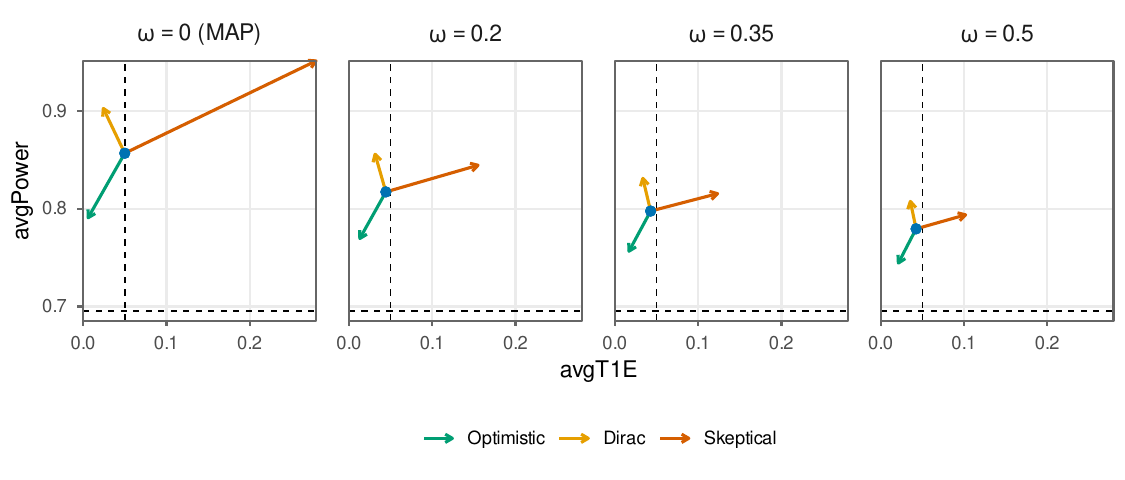} 

}

\caption{Trials with a total of 40 patients, allocated as in Table~\ref{tab:splits}, under the SC, with one panel for each analysis prior. Each arrow starts at the blue dot, avgT1E and avgPower under the MAP design prior for which the trials are planned, and ends at the values under the optimistic design prior $N(36, 4.9^2)$, a Dirac point mass at the historical mean 50, or the skeptical design prior $N(90, 17.6^2)$. The dashed lines are the values of the trial without borrowing.}\label{fig:switched}
\end{figure}

\end{knitrout}

\FloatBarrier
\section{Discussion}\label{sec:discussion}
We calculated the sample size of trials that borrow historical controls so that avgPower, the power averaged over a design prior on the control mean, reaches a target. For normal priors avgPower and avgT1E have closed forms, and with aligned analysis and design priors each patient the prior is worth replaces one concurrent control. The closed forms include the fixed power prior, the most commonly used approach in phase II trials that borrow external data \citep{weru2026uptake}, and for the MAP prior, the second most used, and its robust version, a single numerical integral replaces simulation.

In practice, the sample size of Bayesian trials is rarely determined in a fully Bayesian way: in the systematic review of \citet{marks2026systematic} only 7 of 164 Bayesian randomized trials
(4\%) used a fully Bayesian method, and most (58\%) combined a Bayesian analysis with a frequentist power calculation at fixed parameter values. Our approach can be considered a middle ground between a fully Bayesian and this hybrid approach, since it fixes
the treatment effect, as the hybrid one does, but averages over a design prior on the control mean. Under normal priors, the inequality behind its sample sizes is the one that \citet{whitehead2008bayesian} reach under the SC from a posterior criterion, which we see as a reassurance on the validity of avgPower, since a sample size that meets one criterion also meets the other.

For trials that borrow on
the control arm, the sample size is often found by simulation \citep{chen2011bayesian, yuan2022bayesian}, and, to our knowledge, only \citet{qi2023sample} average
the power over a MAP prior of the control mean, also by simulation. They use MCMC and, for unbalanced allocations, reduce only the control arm, keeping the treatment arm at the size needed without borrowing, and their application shows results only for the MAP prior without a robust component. Our approach has no Monte Carlo error, searches over both arms for the best allocation, the smallest trial and the smallest arm, and covers the robust MAP prior.
A common alternative is to reduce the control arm by the prior ESS, but there is no consensus
on which ESS to use for a mixture: in our application the moment method resulted in a larger trial than needed while the ELIR and Morita methods resulted in underpowered trials.

The average metrics generalize the classical conditional type I error rate and power, which are the particular case of a Dirac point mass design prior.
They also allow a sensitivity analysis by changing the design prior, the assumed ground truth, to explore how the planned trial behaves under other assumptions about the control mean, in a \textit{`what if'} spirit that is easy to understand for stakeholders and does not require any simulation.
We shifted, scaled and replaced the design prior, but other perturbations are possible, such as reweighting the mixture components or refitting the MAP prior after leaving out one historical study at a time.
These perturbations assume that the treatment effect stays at $\delta$ whatever the control mean, so that a drift moves both arms by the same amount. If a drift also reduces the effect, for instance when a better response in the control arm leaves less room for improvement in the treatment arm, avgPower can be evaluated at a smaller $\delta$.

Shifting the design prior also allows to find the sweet spot, the interval of shifts in which the trial with borrowing
has both a lower avgT1E and a higher avgPower than the trial without borrowing. Since the sweet spot depends on $\omega$, the weight can be chosen according to how plausible we find
a shift of the control mean away from the historical controls. As expected, the trial planned with the MAP prior, which borrows the most, is the most sensitive to a wrong design prior, and the robust priors protect against it at the price of the borrowing gain.

Our results are for a normal endpoint with known $\sigma$ and for normal priors, including the fixed power prior, and MAP and robust MAP priors. Other endpoints, such as binary or count, can be approximated on the log odds or log rate scale with the same formulas, but an exact calculation would need its own treatment. The standard deviation $\sigma$ could also be given a prior, built from historical studies \citep{de2007using, chen2011bayesian, schmidli2017variance} or as a gamma prior on the precision \citep{whitehead2008bayesian}, although \citet{walley2015advantages} found that integrating over it changed little compared with a fixed best estimate.
For the MAP priors we used a unit information hyperprior on the population mean and a half normal prior with a scale set relative to $\sigma$ on the heterogeneity, but when few historical studies are available
the choice of the prior for $\tau$ requires particular care \citep{rover2021weakly}, so the sensitivity of the sample sizes to it should be studied.

Other analysis priors, such as the empirical Bayes power prior \citep{gravestock2017adaptive, gravestock2019power} or the commensurate prior \citep{hobbs_2011}, could be used, as could robust components with heavier tails, such as a $t$ distribution, or with a data dependent location \citep{weru_information_2026}.
An informative analysis prior on the treatment effect $\delta$ is possible if prior knowledge about it is available, but a prior that favors a benefit conflicts with the point null hypothesis $\delta = 0$ and can inflate the type I error rate, so other metrics have been proposed \citep{best_beyond_2025}.

A design prior on $\delta$, elicited for instance from experts \citep{spiegelhalter1986predictive, walley2015advantages}, gives what is called predictive power \citep{spiegelhalter_monitoring_1986, micheloud_power_2022}, assurance \citep{ohagan_assurance_2005} or probability of success \citep{ibrahim2015bayesian}, which answers a different question: how likely the trial is to succeed when the effect is uncertain, rather than how likely it is to detect a given effect.
It is preferable when the planned effect is an uncertain estimate, such as that of a study to be replicated \citep{micheloud_power_2022}, whereas we plan for a given effect, as in a classical power calculation.
As a target for the sample size, this probability also has limits: since the design prior can give weight to effects of zero or less, it includes the successes of a treatment that is no better than the control, and as the sample size grows it tends to the prior probability of a benefit, not to 100\% \citep{micheloud_power_2022}, so the usual targets of 80\% or 90\% may be out of reach \citep{walley2015advantages, kunzmann2021review}.
Future work may include sample sizes based on this probability, covariate adjustment, interim analyses \citep{gsponer_practical_2014}, adaptive allocation with sample size based on prior-data conflict \citep{hobbs2013adaptive, schmidli_robust_2014}, and several treatment arms sharing one control \citep{whitehead2015bayesian}.

\section*{Acknowledgements}
We used Claude (Anthropic) for language and grammar checking, for checking mathematical derivations, and for reviewing and debugging R code during manuscript preparation. We reviewed, revised and approved all AI-assisted content and take full responsibility for the final manuscript.

\section*{Funding}
This research received no specific funding.

\section*{Conflict of Interest}
The authors declare no competing interests.

\section*{Software and Data Availability}
All results are obtained with \texttt{R} 4.6.2 and the package \texttt{RBesT} 1.12.1 \citep{weber_applying_2021}.
The source code is available at \url{https://github.com/SaveFonta/Bayesian_SSD}, archived at \doi{10.5281/zenodo.25297670}, together with the \texttt{R} package \texttt{avgPowerSSD}, which builds on \texttt{RBesT} to compute average metrics
and perform the sample size calculation (see Appendix~\ref{app:pkg} for an example).
The flat priors on the treatment mean, and on the control mean without borrowing, are approximated by normal priors with standard deviation $100\sigma$.
The historical placebo arms are given in the dataset \texttt{crohn} from \texttt{RBesT}.

\bibliographystyle{plainnat}
\bibliography{references}

\ifdefined\noappendix\else

\clearpage
\appendix
\numberwithin{equation}{section}
\numberwithin{table}{section}
\numberwithin{figure}{section}
\renewcommand{\theequation}{\thesection\arabic{equation}}
\renewcommand{\thetable}{\thesection\arabic{table}}
\renewcommand{\thefigure}{\thesection\arabic{figure}}

\section{Derivations for the Normal Case}\label{app:closed}

\subsection{Closed form average power}
\label{app:closed_1}
\paragraph{Derivation of the posterior decision rule}

Let $\bar y_C$ and $\bar y_T$ be the observed sample means of the control and treatment arms.
Conditional on the true parameters, independently,
\begin{align*}
  \bar y_C \mid \theta_C &\sim N(\theta_C, \sigma^2/n_C),\\
  \bar y_T \mid \theta_T &\sim N(\theta_T, \sigma^2/n_T),
\end{align*}
where $\sigma^2$ is known. The treatment effect is $\delta = \theta_T - \theta_C$ and without loss of generality the null value is zero.

The analysis prior on the control mean is
$\pi_A(\theta_C) = N(\mu_A, \sigma^2/n_A)$, and the prior on the treatment mean is flat.
By normal normal conjugacy, $\theta_C \mid \bar y_C \sim N\big(\lambda\bar y_C + (1-\lambda)\mu_A,\, \sigma^2/m\big)$, with
\[
  m = n_A + n_C,
  \qquad
  \lambda = \frac{n_C/\sigma^2}{n_A/\sigma^2 + n_C/\sigma^2} = \frac{n_C}{m}.
\]
With a flat prior, the posterior of the treatment mean is
driven by the likelihood alone, $\theta_T \mid \bar y_T \sim N(\bar y_T, \sigma^2/n_T)$.

The two arms are independent, so the posterior of $\delta$ is normal,
$\delta \mid \bar y_C, \bar y_T \sim N(\hat\delta, \sigma_{\mathrm{post}}^2)$, with
\begin{align*}
  \hat\delta &= \bar y_T - \lambda\bar y_C - (1-\lambda)\mu_A,\\
  \sigma_{\mathrm{post}}^2 &= \frac{\sigma^2}{n_T} + \frac{\sigma^2}{m}.
\end{align*}
Under the SC the trial is a success if
\begin{equation}\label{eq:app_decision_rule}
  P(\delta > 0 \mid \bar y_C, \bar y_T) = 1 - \Phi\left(\frac{0 - \hat\delta}{\sigma_{\mathrm{post}}}\right) \ge p.
\end{equation}
Rewriting this inequality in terms of $\hat\delta$:
\begin{align}
  1 - \Phi\left(\frac{0 - \hat\delta}{\sigma_{\mathrm{post}}}\right) \ge p
  &\iff \Phi\left(\frac{\hat\delta}{\sigma_{\mathrm{post}}}\right) \ge p \nonumber\\
  &\iff \frac{\hat\delta}{\sigma_{\mathrm{post}}} \ge \Phi^{-1}(p) = z_p \nonumber\\
  &\iff \hat\delta \ge z_p\sigma_{\mathrm{post}} = k. \label{eq:app_success}
\end{align}
The same steps applied to the second condition of the DC, with a general success threshold $\gamma$ in place of 0.5,
$P(\delta > \DV \mid \bar y_C, \bar y_T) = \Phi\{(\hat\delta - \DV)/\sigma_{\mathrm{post}}\} \ge \gamma$, give
$\hat\delta \ge \DV + z_\gamma\sigma_{\mathrm{post}}$, which is $\hat\delta \ge \DV$ for $\gamma = 0.5$, the value used in the main text. Both conditions are
thresholds on $\hat\delta$, so the DC holds if and only if
$\hat\delta \ge \max\{k, \DV + z_\gamma\sigma_{\mathrm{post}}\}$.

\paragraph{Conditional power and type I error rate}

To evaluate the power and the type I error rate under repetitions of the trial, we derive the sampling distribution of
$\hat\delta$.

By linearity of expectation, with
$\mathrm{E}[\bar y_C \mid \theta_C] = \theta_C$ and $\mathrm{E}[\bar y_T \mid \theta_C, \delta] = \theta_C + \delta$,
\begin{align}
  \mathrm{E}[\hat\delta \mid \theta_C, \delta]
  &= \mathrm{E}[\bar y_T \mid \theta_C, \delta] - \lambda\,\mathrm{E}[\bar y_C \mid \theta_C] - (1-\lambda)\mu_A \nonumber\\
  &= \theta_C + \delta - \lambda\theta_C - (1-\lambda)\mu_A \nonumber\\
  &= \delta + (1-\lambda)(\theta_C - \mu_A). \label{eq:app_expected_delta}
\end{align}

The arms are independent and $\mu_A$ is a constant, so
\begin{align}
  \mathrm{Var}(\hat\delta \mid \theta_C, \delta)
  &= \mathrm{Var}(\bar y_T) + \lambda^2\,\mathrm{Var}(\bar y_C) \nonumber\\
  &= \sigma^2/n_T + \lambda^2\sigma^2/n_C \;=\; \sigma_{\mathrm{cond}}^2. \label{eq:app_variance_delta}
\end{align}
The sampling distribution conditioned on $\theta_C$ is therefore
$\hat\delta \mid \theta_C, \delta \sim N\big(\delta + (1-\lambda)(\theta_C - \mu_A),\, \sigma_{\mathrm{cond}}^2\big)$.

For a true control mean $\theta_C^*$ the conditional power is the probability that
$\hat\delta$ exceeds $k$,
\begin{equation}\label{eq:app_power}
  \mathrm{Pow}(\theta_C^*, \delta) = P(\hat\delta \ge k \mid \theta_C^*, \delta)
  = 1 - \Phi\left(\frac{k - \{\delta + (1-\lambda)(\theta_C^* - \mu_A)\}}{\sigma_{\mathrm{cond}}}\right),
\end{equation}
and the conditional type I error rate is the case $\delta = 0$.

\paragraph{avgPower and avgT1E}

To obtain avgPower we integrate the conditional power of Equation~\eqref{eq:app_power} over the design prior
$\pi_D = N(\mu_D, \sigma_D^2)$,
\begin{equation}\label{eq:app_integral}
  \avgPow(\delta) = \int \mathrm{Pow}(\theta_C, \delta)\,\pi_D(\theta_C)\,d\theta_C .
\end{equation}
Instead of integrating the normal distribution function directly, we use that
$\mathrm{Pow}(\theta_C, \delta) = P(\hat\delta \ge k \mid \theta_C, \delta)$. By the law of total probability, the
integral is the probability that $\hat\delta \ge k$ when $\theta_C$ is drawn from $\pi_D$ and it therefore suffices
to find the marginal distribution of $\hat\delta$ given $\delta$.

By the law of total expectation,
\begin{align}\label{eq:app_marg_mean}
  \mathrm{E}[\hat\delta \mid \delta]
  &= \mathrm{E}_{\theta_C}\big[\mathrm{E}[\hat\delta \mid \delta, \theta_C]\big] \notag \\
  &= \mathrm{E}_{\theta_C}\big[\delta + (1-\lambda)(\theta_C - \mu_A)\big] \notag \\
  &= \delta + (1-\lambda)(\mu_D - \mu_A).
\end{align}
By the law of total variance,
\begin{align}
  \mathrm{Var}(\hat\delta \mid \delta)
  &= \mathrm{E}_{\theta_C}\big[\sigma_{\mathrm{cond}}^2\big]
   + \mathrm{Var}_{\theta_C}\big(\delta + (1-\lambda)(\theta_C - \mu_A)\big) \nonumber\\
  &= \sigma_{\mathrm{cond}}^2 + (1-\lambda)^2\sigma_D^2 \nonumber\\
  &= \lambda^2\sigma^2/n_C + \sigma^2/n_T + (1-\lambda)^2\sigma_D^2 \;=\; \sigma_{\mathrm{marg}}^2. \label{eq:app_marg_var}
\end{align}
Thus we can write:
\begin{equation}\label{eq:app_marg_dist}
  \hat\delta \mid \delta \sim N\big(\delta + (1-\lambda)(\mu_D - \mu_A),\, \sigma_{\mathrm{marg}}^2\big).
\end{equation}

By Equation~\eqref{eq:app_integral}, avgPower is the probability that this distribution exceeds $k$,
\begin{equation}\label{eq:app_avgpow}
  \avgPow(\delta) = 1 - \Phi\left(\frac{k - \{(1-\lambda)(\mu_D - \mu_A) + \delta\}}{\sigma_{\mathrm{marg}}}\right),
\end{equation}
which is Equation~\eqref{eq:closed}, and setting $\delta = 0$ gives avgT1E. For the DC
$k$ is replaced by $\max\{k, \DV + z_\gamma\sigma_{\mathrm{post}}\}$, which is $\max\{k, \DV\}$ for $\gamma = 0.5$.

\paragraph{Properties}
\begin{itemize}
    \item At the center of the design prior, $\theta_C^* = \mu_D$, the arguments of $\Phi$ in Equation~\eqref{eq:app_power},
$Z_{\mathrm{cond}}$, and in Equation~\eqref{eq:app_avgpow}, $Z_{\mathrm{marg}}$, have identical numerators. The
denominators differ: by Equation~\eqref{eq:app_marg_var}, $\sigma_{\mathrm{marg}}^2 = \sigma_{\mathrm{cond}}^2 + (1-\lambda)^2\sigma_D^2 > \sigma_{\mathrm{cond}}^2$
whenever $\lambda < 1$ and $\sigma_D^2 > 0$. Hence $|Z_{\mathrm{marg}}| < |Z_{\mathrm{cond}}|$ whenever the numerator is
nonzero, and since $\Phi$ is increasing with $\Phi(0) = 0.5$, the average metric lies closer to $0.5$ than its
conditional counterpart.

\item Let $\mu_D = \mu_A$ and $\sigma_D^2 = \sigma^2/n_A$.
The bias term vanishes, and in the marginal variance
\begin{align*}
  \lambda^2\sigma^2/n_C + (1-\lambda)^2\sigma^2/n_A
  &= \left(\frac{n_C}{m}\right)^2\frac{\sigma^2}{n_C} + \left(\frac{n_A}{m}\right)^2\frac{\sigma^2}{n_A}
   = \frac{\sigma^2(n_C + n_A)}{m^2} = \frac{\sigma^2}{m}.
\end{align*}
Therefore $\sigma_{\mathrm{marg}}^2 = \sigma^2/m + \sigma^2/n_T = \sigma_{\mathrm{post}}^2$. With $k = z_p\sigma_{\mathrm{post}}$,
\[
  \avgPow(\delta) = 1 - \Phi\left(\frac{k - \delta}{\sigma_{\mathrm{post}}}\right) = \Phi\left(\frac{\delta}{\sigma_{\mathrm{post}}} - z_p\right),
  \qquad \text{and} \qquad
  \avgTIE = 1 - \Phi(z_p) = 1 - p.
\]

\item For $1 - \lambda > 0$,
$\sigma_{\mathrm{marg}}^2 = \lambda^2\sigma^2/n_C + \sigma^2/n_T + (1-\lambda)^2\sigma_D^2 \to \infty$ as $\sigma_D^2 \to \infty$. The argument of $\Phi$ in
Equation~\eqref{eq:app_avgpow} then tends to $0$, so both average metrics converge to $\Phi(0) = 0.5$ for any
analysis prior with $n_A > 0$.
\end{itemize}

\subsection{Sample size under the DC}
\label{app:dc_normal}
For the DC the success condition is $\hat\delta \ge \max\{k, \DV\}$, which makes its avgPower the smaller of avgPower of the SC and the probability that $\hat\delta$ exceeds $\DV$. The first reaches the target when Inequality~\eqref{eq:constraint} holds, and the second when the same inequality holds with $n_0^{\SC}$ replaced by $n_0^{\DV} = 2\sigma^2 z_{1-\beta}^2/(\delta - \DV)^2$, for $\delta > \DV$. The DC therefore reaches the target avgPower when the left side of Inequality~\eqref{eq:constraint} is at most $2/n_0^{\DC}$, with $n_0^{\DC} = \max(n_0^{\SC}, n_0^{\DV})$.

\citet{roychoudhury_beyond_2018} note that in a very small trial the DC adds nothing: if the left side is at least $2/n_0^{\min}$, with $n_0^{\min} = 2\sigma^2 z_p^2/\DV^2$, every significant estimate already exceeds $\DV$ and the DC reduces to the SC.

\section{Results Under the Dual Criterion}\label{app:dc}

This appendix repeats the sample sizes of Section~\ref{sec:crohn-robust} under the DC. Since the DC requires larger sample sizes, the fixed totals and numbers of controls are larger than under the SC.

\label{app:dc_MAP}

\begin{table}[H]

\caption{\label{tab:sizesdc}Smallest trial that reaches an avgPower of 80\% at $\delta = 60$ under the DC, with total sample size $n^*$, avgT1E in units of $10^{-5}$.}
\centering
\begin{tabular}[t]{lrrrr}
\toprule
Analysis prior & $n_T$ & $n_C$ & $n^*$ & avgT1E ($\times 10^{-5}$)\\
\midrule
MAP ($\omega = 0$) & 109.8 & 75.9 & 185.7 & 3.0\\
Robust MAP ($\omega = 0.2$) & 109.5 & 77.9 & 187.3 & 2.8\\
Robust MAP ($\omega = 0.35$) & 109.3 & 80.0 & 189.3 & 2.7\\
Robust MAP ($\omega = 0.5$) & 109.1 & 82.9 & 192.0 & 2.5\\
No borrowing & 109.7 & 109.7 & 219.4 & 1.3\\
\bottomrule
\end{tabular}
\end{table}

\begin{table}[H]
\centering
\caption{\label{tab:splitsdc}Best allocation of a fixed total of 60, 80 and 100 patients, written as $n_T + n_C$, with its avgPower, under the DC.}
\centering
\resizebox{\ifdim\width>\linewidth\linewidth\else\width\fi}{!}{
\begin{tabular}[t]{lrrrrrr}
\toprule
\multicolumn{1}{c}{ } & \multicolumn{2}{c}{$n = 60$} & \multicolumn{2}{c}{$n = 80$} & \multicolumn{2}{c}{$n = 100$} \\
\cmidrule(l{3pt}r{3pt}){2-3} \cmidrule(l{3pt}r{3pt}){4-5} \cmidrule(l{3pt}r{3pt}){6-7}
Analysis prior & Allocation & avgPower & Allocation & avgPower & Allocation & avgPower\\
\midrule
MAP ($\omega = 0$) & 60.0 +  0.0 & 0.708 & 57.0 + 23.0 & 0.726 & 66.7 + 33.3 & 0.743\\
Robust MAP ($\omega = 0.2$) & 43.4 + 16.6 & 0.702 & 54.5 + 25.5 & 0.723 & 65.1 + 34.9 & 0.741\\
Robust MAP ($\omega = 0.35$) & 41.7 + 18.3 & 0.699 & 52.6 + 27.4 & 0.721 & 63.1 + 36.9 & 0.739\\
Robust MAP ($\omega = 0.5$) & 39.7 + 20.3 & 0.695 & 50.5 + 29.5 & 0.717 & 61.5 + 38.5 & 0.736\\
No borrowing & 30.0 + 30.0 & 0.670 & 40.0 + 40.0 & 0.694 & 50.0 + 50.0 & 0.715\\
\bottomrule
\end{tabular}}
\end{table}

\begin{table}[H]

\caption{\label{tab:constraineddc}Smallest trial reaching an avgPower of 80\% when only $n_C$ concurrent controls are available, written as $n_T + n_C$, under the DC. A ``-'' means that avgPower stays below 80\% for every number of treated patients up to 1000.}
\centering
\begin{tabular}[t]{lrrrrr}
\toprule
Analysis prior & $n_C = 20$ & $n_C = 40$ & $n_C = 60$ & $n_C = 80$ & $n_C = 100$\\
\midrule
MAP ($\omega = 0$) & 918.8 + 20 & 205.2 + 40 & 131.9 + 60 & 106.0 + 80 & 92.9 + 100\\
Robust MAP ($\omega = 0.2$) & - & 223.4 + 40 & 135.7 + 60 & 107.4 + 80 & 93.7 + 100\\
Robust MAP ($\omega = 0.35$) & - & 248.9 + 40 & 140.6 + 60 & 109.3 + 80 & 94.6 + 100\\
Robust MAP ($\omega = 0.5$) & - & 296.7 + 40 & 148.3 + 60 & 112.1 + 80 & 96.1 + 100\\
No borrowing & - & - & 639.5 + 60 & 174.5 + 80 & 121.5 + 100\\
\bottomrule
\end{tabular}
\end{table}

\section{Further Sensitivity Results}\label{app:sens}

This appendix repeats the sensitivity analyses of Section~\ref{sec:crohn-drift} for the smallest trials of Table~\ref{tab:sizes}, which all reach an avgPower of 80\% under the MAP design prior. The robust priors again protect better against a wrong design prior than the MAP prior, whose smallest trial has no controls.

\begin{knitrout}
\definecolor{shadecolor}{rgb}{0.969, 0.969, 0.969}\color{fgcolor}\begin{figure}[H]

{\centering \includegraphics[width=\maxwidth]{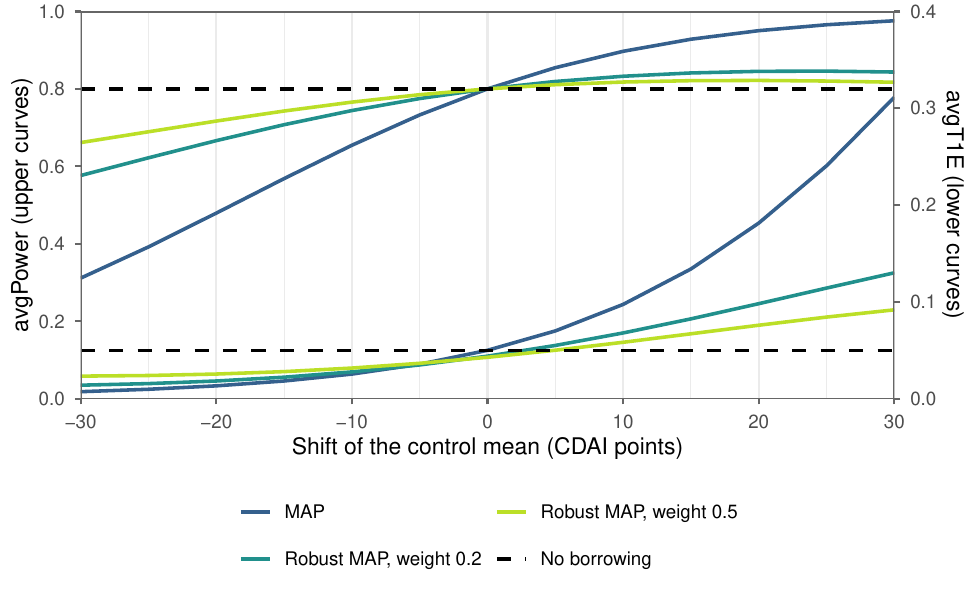} 

}

\caption{Smallest trials of Table~\ref{tab:sizes} under the SC: avgPower (upper curves, left axis) and avgT1E (lower curves, right axis) when the MAP design prior is shifted by $s$ CDAI points. The lines are the analysis priors, and the dashed line is the trial without borrowing. The robust MAP prior with $\omega = 0.35$ is not shown, since its curves lie between those with $\omega = 0.2$ and $\omega = 0.5$.}\label{fig:shifted_smallest}
\end{figure}

\end{knitrout}

\begin{knitrout}
\definecolor{shadecolor}{rgb}{0.969, 0.969, 0.969}\color{fgcolor}\begin{figure}[H]

{\centering \includegraphics[width=\maxwidth]{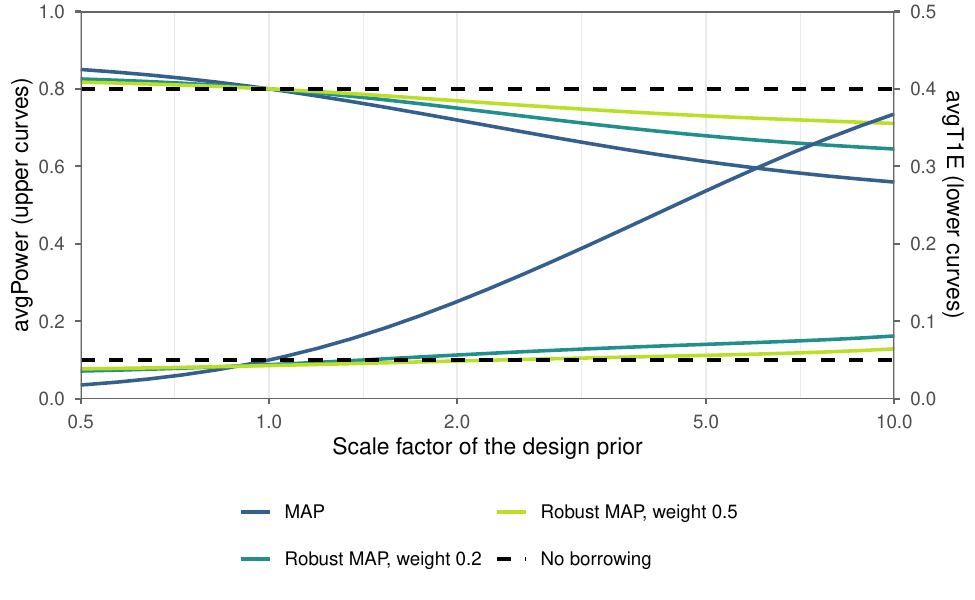} 

}

\caption{Smallest trials of Table~\ref{tab:sizes} under the SC: avgPower (upper curves, left axis) and avgT1E (lower curves, right axis) when the standard deviations of the MAP design prior are multiplied by a factor $c$ and its means are unchanged. The lines are the analysis priors, and the dashed line is the trial without borrowing. The robust MAP prior with $\omega = 0.35$ is not shown, since its curves lie between those with $\omega = 0.2$ and $\omega = 0.5$.}\label{fig:scaled_smallest}
\end{figure}

\end{knitrout}

\begin{knitrout}
\definecolor{shadecolor}{rgb}{0.969, 0.969, 0.969}\color{fgcolor}\begin{figure}[H]

{\centering \includegraphics[width=\textwidth]{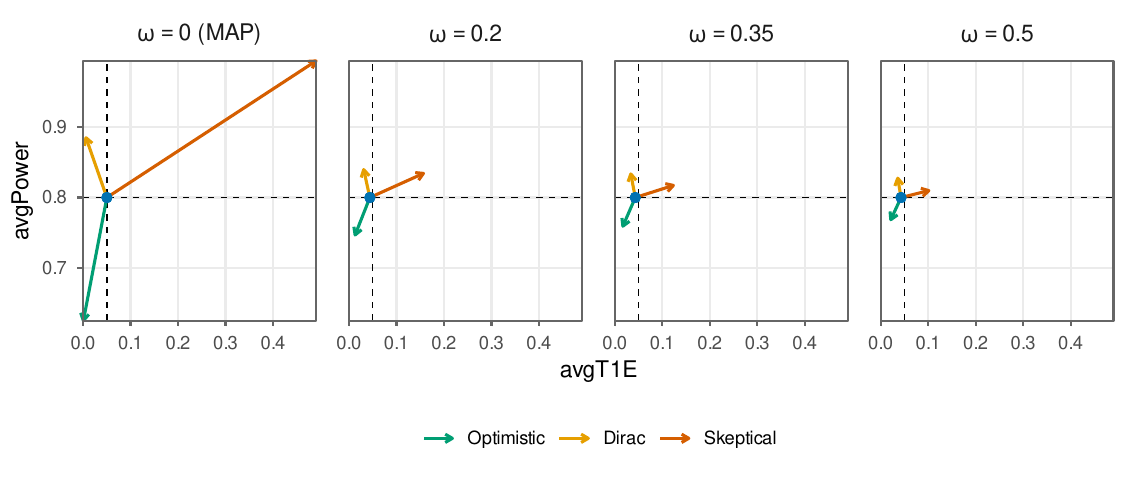} 

}

\caption{Smallest trials of Table~\ref{tab:sizes} under the SC, with one panel for each analysis prior. Each arrow starts at the blue dot, avgT1E and avgPower under the MAP design prior for which the trials are planned, and ends at the values under the optimistic design prior $N(36, 4.9^2)$, a Dirac point mass at the historical mean 50, or the skeptical design prior $N(90, 17.6^2)$. The dashed lines are the values of the trial without borrowing.}\label{fig:switched_smallest}
\end{figure}

\end{knitrout}

\section{Example of the Sample Size Calculation in R}\label{app:pkg}

The code below calculates the sample size for an invented example with three historical control arms, with the R package \texttt{avgPowerSSD}, available on GitHub.

\begin{knitrout}
\definecolor{shadecolor}{rgb}{0.969, 0.969, 0.969}\color{fgcolor}\begin{kframe}
\begin{alltt}
\hlcom{# install.packages("remotes")}
\hlcom{# remotes::install_github("SaveFonta/Bayesian_SSD", subdir = "pkg")}

\hlkwd{library}\hldef{(RBesT)}         \hlcom{# version 1.12.1 or later is required}
\hlkwd{library}\hldef{(avgPowerSSD)}
\end{alltt}
\end{kframe}
\end{knitrout}

\begin{knitrout}
\definecolor{shadecolor}{rgb}{0.969, 0.969, 0.969}\color{fgcolor}\begin{kframe}
\begin{alltt}
\hlcom{# Three historical control arms with n = 50, 60 and 80 patients, and an}
\hlcom{# estimated standard deviation of the endpoint of 15}
\hldef{sigma} \hlkwb{<-} \hlnum{15}
\hldef{data} \hlkwb{<-} \hlkwd{data.frame}\hldef{(}\hlkwc{study} \hldef{=} \hlkwd{c}\hldef{(}\hlsng{"A"}\hldef{,} \hlsng{"B"}\hldef{,} \hlsng{"C"}\hldef{),} \hlkwc{n} \hldef{=} \hlkwd{c}\hldef{(}\hlnum{50}\hldef{,} \hlnum{60}\hldef{,} \hlnum{80}\hldef{),} \hlkwc{y} \hldef{=} \hlkwd{c}\hldef{(}\hlnum{20}\hldef{,} \hlnum{22}\hldef{,} \hlnum{18}\hldef{))}
\hldef{data}\hlopt{$}\hldef{y.se} \hlkwb{<-} \hldef{sigma} \hlopt{/} \hlkwd{sqrt}\hldef{(data}\hlopt{$}\hldef{n)}

\hlcom{# MAP prior of the control mean: fit by MCMC, then approximate by a mixture of 3 normals}
\hlkwd{set.seed}\hldef{(}\hlnum{1}\hldef{)}
\hldef{gmap} \hlkwb{<-} \hlkwd{gMAP}\hldef{(}
  \hlkwd{cbind}\hldef{(y, y.se)} \hlopt{~} \hlnum{1} \hlopt{|} \hldef{study,} \hlkwc{weights} \hldef{= n,} \hlkwc{data} \hldef{= data,} \hlkwc{family} \hldef{= gaussian,}
  \hlkwc{beta.prior} \hldef{=} \hlkwd{cbind}\hldef{(}\hlnum{0}\hldef{, sigma),} \hlkwc{tau.dist} \hldef{=} \hlsng{"HalfNormal"}\hldef{,}
  \hlkwc{tau.prior} \hldef{=} \hlkwd{cbind}\hldef{(}\hlnum{0}\hldef{, sigma} \hlopt{/} \hlnum{2}\hldef{)}
\hldef{)}
\hldef{p_MAP} \hlkwb{<-} \hlkwd{automixfit}\hldef{(gmap,} \hlkwc{Nc} \hldef{=} \hlnum{3}\hldef{)}

\hlcom{# Note that Nc = 1 returns a single normal}
\hlcom{# making it possible to use the closed forms of the paper}

\hlcom{# Robust version, with a probability of 20% that the control mean of the new}
\hlcom{# trial is not exchangeable with the historical ones}
\hldef{p_robust} \hlkwb{<-} \hlkwd{robustify}\hldef{(p_MAP,} \hlkwc{weight} \hldef{=} \hlnum{0.2}\hldef{,} \hlkwc{mean} \hldef{=} \hlkwd{mean}\hldef{(p_MAP))}

\hlcom{# Vague analysis prior on the treatment arm}
\hldef{p_vague} \hlkwb{<-} \hlkwd{mixnorm}\hldef{(}\hlkwd{c}\hldef{(}\hlnum{1}\hldef{,} \hlkwd{mean}\hldef{(p_robust), sigma} \hlopt{*} \hlnum{100}\hldef{),} \hlkwc{sigma} \hldef{= sigma)}

\hlcom{# Decision: success when P(delta > 0 | data) >= 0.95.}
\hlcom{# Target: an avgPower of 90% at delta = 10, with the MAP prior as design prior}
\hldef{decision} \hlkwb{<-} \hlkwd{decision2S}\hldef{(}\hlkwc{pc} \hldef{=} \hlnum{0.95}\hldef{,} \hlkwc{qc} \hldef{=} \hlnum{0}\hldef{,} \hlkwc{lower.tail} \hldef{=} \hlnum{FALSE}\hldef{)}

\hlcom{# How many patients in the treatment and in the control arm?}
\hlkwd{ssize_total2S}\hldef{(}\hlkwc{prior1} \hldef{= p_vague,} \hlkwc{prior2} \hldef{= p_robust,} \hlkwc{decision} \hldef{= decision,}
              \hlkwc{delta} \hldef{=} \hlnum{10}\hldef{,} \hlkwc{design_prior2} \hldef{= p_MAP,} \hlkwc{avgPower} \hldef{=} \hlnum{0.9}\hldef{)  |>}
              \hlkwd{round}\hldef{(}\hlkwc{digits} \hldef{=} \hlnum{2}\hldef{)}
\end{alltt}
\begin{verbatim}
#>      n1    n2 n_total ratio avg_power
#> 1 36.87 25.44   62.31  1.45       0.9
\end{verbatim}
\begin{alltt}
\hlcom{# How many treated patients if only 20 controls are available?}
\hlkwd{ssize_arm2S}\hldef{(}\hlkwc{prior1} \hldef{= p_vague,} \hlkwc{prior2} \hldef{= p_robust,} \hlkwc{decision} \hldef{= decision,}
            \hlkwc{delta} \hldef{=} \hlnum{10}\hldef{,} \hlkwc{design_prior2} \hldef{= p_MAP,} \hlkwc{avgPower} \hldef{=} \hlnum{0.9}\hldef{,} \hlkwc{n2} \hldef{=} \hlnum{20}\hldef{)  |>}
            \hlkwd{round}\hldef{(}\hlkwc{digits} \hldef{=} \hlnum{2}\hldef{)}
\end{alltt}
\begin{verbatim}
#>      n1 n2 n_total ratio avg_power
#> 1 44.94 20   64.94  2.25       0.9
\end{verbatim}
\begin{alltt}
\hlcom{# What is the best allocation of a fixed total of 40 patients?}
\hlkwd{ssize_alloc2S}\hldef{(}\hlkwc{prior1} \hldef{= p_vague,} \hlkwc{prior2} \hldef{= p_robust,} \hlkwc{decision} \hldef{= decision,}
              \hlkwc{delta} \hldef{=} \hlnum{10}\hldef{,} \hlkwc{design_prior2} \hldef{= p_MAP,} \hlkwc{n} \hldef{=} \hlnum{40}\hldef{) |>}
              \hlkwd{round}\hldef{(}\hlkwc{digits} \hldef{=} \hlnum{2}\hldef{)}
\end{alltt}
\begin{verbatim}
#>      n1    n2 n_total ratio avg_power
#> 1 25.61 14.39      40  1.78      0.79
\end{verbatim}
\end{kframe}
\end{knitrout}

\fi

\end{document}